\documentclass[11pt]{article}
\usepackage[preprint]{acl}
\usepackage{times,latexsym}
\usepackage[T1]{fontenc}
\usepackage[utf8]{inputenc}
\usepackage{microtype}
\usepackage{graphicx,amsmath,booktabs}
\title{RillTTS: Compact Zero-Shot Text-to-Speech for Real-Time Streaming}
\author{Xin Jin, Biao Liu, Haoyuan Xie, Zengqiang Shang\thanks{Corresponding authors: 
  shangzengqiang@hccl.ioa.ac.cn and zhangpengyuan@hccl.ioa.ac.cn.}, Pengyuan Zhang\footnotemark[1] \\
  Key Laboratory of Speech Acoustics and Content Understanding, \\
Institute of Acoustics, Chinese Academy of Sciences, China \\
  \texttt{jinxin@hccl.ioa.ac.cn}}
\begin{document}
\maketitle
\begin{abstract}
Real-time zero-shot text-to-speech must preserve the voice of an unseen speaker while delivering audio fast enough for continuous playback. We present RillTTS, a 58M-parameter model for streaming English and Mandarin synthesis. RillTTS uses chunkwise flow matching to generate acoustic latents conditioned on the target text, a short reference recording, and previously generated chunks. Each completed chunk is decoded and released immediately. With eight sampling steps per chunk and reference audio registered in advance, RillTTS achieves a real-time factor of 0.669, below all four compact baselines. On both language subsets of Seed-TTS, it achieves higher speaker similarity than all four compact baselines, with an English word error rate of 2.86\% and a Mandarin character error rate of 2.74\%. Four-step distribution matching distillation further reduces the real-time factor by 59\% and the median time to first audio by 268\,ms, with a modest decrease in synthesis quality. \href{https://11jo17e.github.io/RillTTS-demo-page/}{Demo Page}

\end{abstract}

\section{Introduction}
Real-time streaming text-to-speech (TTS) must start playback promptly and synthesize the rest of an utterance fast enough to sustain it. In zero-shot TTS, the system must also preserve the voice of an unseen speaker from a short reference recording. We study English and Mandarin synthesis on a CPU, with the complete target text available when the request begins. This setting calls for measuring both time to first audio and generation speed alongside transcription accuracy and speaker similarity.

We present RillTTS, a compact flow-matching model that generates consecutive chunks of continuous acoustic latents. Each completed chunk is decoded for playback, and its latents become part of the context for subsequent speech. Frames in the current chunk can interact while attending to the encoded text, the original voice reference, and earlier acoustic frames. A short first chunk limits how much audio must be generated before playback starts. Longer subsequent chunks let the model refine more neighboring frames jointly. Separate guidance terms control the influence of the text and of the original recording while the generated history stays fixed.

Streaming also limits how much computation the model can spend on each chunk. We distill the guided generator to take four Euler steps with one conditional prediction per step. We first fit the student to guided teacher trajectories and then apply distribution matching. In the trajectory stage, we expose the student to its own intermediate states and completed chunks, which it will also encounter at inference. Comparing the student before and after distribution matching lets us measure the effect of that stage at a fixed inference budget.

This work makes three contributions. First, we introduce RillTTS, a 58M-parameter flow generator that combines chunkwise acoustic generation with an asymmetric chunk schedule to balance startup latency and sustained throughput. Second, we introduce reference-specific guidance that reinforces speaker identity while preserving the generated acoustic history. RillTTS achieves higher speaker similarity than all four compact baselines on both standard Seed-TTS subsets, with a real-time factor of 0.669 on matched CPU requests with pre-registered references. Third, we combine trajectory warm-start with distribution matching to enable four-step, single-branch generation. Distribution matching further improves transcription accuracy and speaker similarity, while the distilled student reduces real-time factor by 59\% relative to the eight-step teacher.

\section{Related Work}
\paragraph{Compact zero-shot TTS.}
VALL-E formulates zero-shot TTS as language modeling over discrete speech codes~\citep{valle}, and Voicebox uses flow matching to generate continuous speech features conditioned on text and audio context~\citep{voicebox}. In continuous latent space, Pocket TTS uses an autoregressive backbone and a flow head to generate one latent frame at a time~\citep{pocket}. RillTTS jointly generates multiple neighboring latent frames in each step of acoustic continuation.

\paragraph{Streaming speech synthesis.}
LiveSpeech groups codec predictions so that it can emit speech incrementally~\citep{livespeech}. CosyVoice~2 uses chunk-aware causal flow matching to map speech tokens from an autoregressive language model to acoustic features~\citep{cosyvoice2}. In RillTTS, the flow model itself generates successive continuous acoustic chunks from text and the reference recording, using previously generated latents as history. The complete target text is available to the model throughout synthesis.

\paragraph{Few-step distillation.}
ProDiff uses mel-spectrograms generated by a diffusion teacher as targets for a student with fewer denoising steps~\citep{prodiff}. CoMoSpeech uses consistency distillation for single-step speech and singing voice synthesis~\citep{comospeech}. ZipVoice distills a compact flow-matching TTS model to reduce sampling steps and fold classifier-free guidance into the distilled predictor~\citep{zipvoice}. CaDiS adapts an offline generator for streaming speech through block-causal fine-tuning, causal consistency distillation, and distribution matching refinement~\citep{cadis}. RillTTS starts from a teacher trained with chunk-causal flow matching. We initialize the student by regressing to guided teacher trajectories, then apply distribution matching~\citep{dmd,dmd2} to chunks generated by the four-step student in their acoustic context.

\section{Method}

\begin{figure*}[!t]
  \centering
  \includegraphics[width=\textwidth]{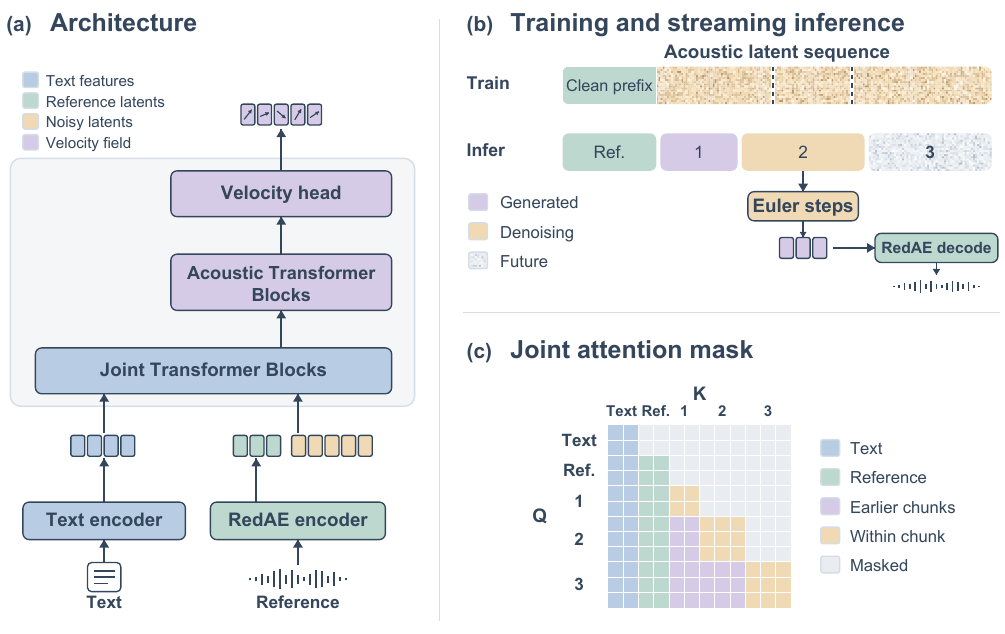}
  \caption{(a) The MMDiT combines text features and acoustic latents to predict a velocity field. (b) Training pairs a clean prefix with a noised continuation from the same utterance. Dashed lines mark random chunk boundaries. Streaming inference denoises and decodes one chunk at a time. (c) Text queries attend only to text. Acoustic queries attend to text and to their own and earlier acoustic chunks.}
  \label{fig:method}
\end{figure*}

We formulate streaming TTS as acoustic continuation (Fig.~\ref{fig:method}). Given the complete target text and a short reference recording, the generator synthesizes one latent chunk at a time, conditioned on the reference and all previously generated chunks. The chunk-causal mask enforces the same chunk-level visibility in training and inference. Each completed chunk is decoded for playback and added to the history for the next chunk.

\subsection{Architecture}
Acoustic continuation puts the reference and the generated speech in a common representation. We use a frozen RedAE codec~\citep{firered} for this purpose. Its encoder maps the 24\,kHz reference waveform to a prefix of 64-dimensional continuous latents at 25\,Hz. Its decoder maps newly generated latents back to waveform samples. In parallel, we concatenate the reference transcript with the target text, giving the text encoder a transcript for the entire acoustic sequence. Four ConvNeXt V2 blocks~\citep{convnextv2} encode English character tokens and Mandarin characters directly.

The two streams meet in a multimodal diffusion transformer (MMDiT)~\citep{mmdit}. Its joint blocks let acoustic frames attend to the encoded text, making the full transcript available as linguistic context throughout synthesis. Text queries attend only to valid text tokens. Subsequent acoustic blocks operate on the acoustic stream. In both block types, the acoustic conditioning combines pooled text context, the flow time of each chunk, and the total duration of the reference and continuation. A velocity head maps the final acoustic representation to the latent velocity field (Fig.~\ref{fig:method}a). The generator has 58.0M parameters, and the text encoder has 6.1M. We use the same generator for each chunk and control which acoustic frames contribute to its predictions.

\subsection{Chunkwise flow matching}
Frames within a chunk are generated jointly. After a chunk is completed, its latents become part of the history for subsequent chunks. A chunk-causal attention mask enforces this order (Fig.~\ref{fig:method}c). Let $b(i)$ be the chunk index of acoustic frame $i$. An acoustic query $i$ can attend to an acoustic key $j$ when $b(j)\leq b(i)$. The diagonal blocks allow frames in the current chunk to interact, and the blocks below the diagonal expose earlier speech. During training we sample boundaries with probability $0.15$ per frame so that the model learns this dependency pattern across different chunk lengths.

We carry the same grouping into the flow matching objective~\citep{flowmatching} by assigning a single flow time to all frames in a chunk. For a clean chunk $x_b$ and Gaussian noise $\epsilon_b$, we draw $t_b$ uniformly from $[0,1]$ and construct the input and target velocity as
\begin{equation}
z_b(t_b) = (1-t_b)\epsilon_b + t_b x_b,
\quad u_b = x_b - \epsilon_b.
\end{equation}
We minimize mean squared error against $u_b$ on supervised frames. Target chunks receive independent times in both training tasks, so visible earlier target chunks are generally noisy. Training on perturbed history may make continuation less sensitive to errors in earlier generated chunks. We probe sensitivity to history perturbations at inference in Section~\ref{sec:acoustic-conditioning}. In continuation training, the initial prefix is held clean.

At inference, we keep the encoded reference and completed chunks fixed at $t=1$ while updating the current chunk $b$. Starting from noise $z_b(0)=\epsilon_b$, an Euler step updates its latent state by
\begin{equation}
  z_b(t_{k+1})=z_b(t_k)+(t_{k+1}-t_k)\,\bar v_b(t_k),
  \label{eq:euler}
\end{equation}
where $\bar v_b(t_k)$ is the sampling velocity evaluated at the current state and conditioned on text and acoustic context. At $t=1$, we decode the resulting latents and add them to the history for the next chunk (Fig.~\ref{fig:method}b). The original reference remains available as the generated history grows.

\subsection{Reference conditioning and guidance}
The reference anchors the voice, while completed chunks provide the immediate acoustic context for continuation. In training, we combine ordinary flow matching on full utterances with a continuation task built from a single utterance. We insert a chunk boundary at the split, keep the initial segment clean at $t=1$, and apply the loss to the remaining frames. At inference, the encoded reference recording takes the role of this clean prefix.

To control the influence of the transcript and the reference separately, we drop text conditioning during training with probability $0.2$. In the continuation task, we independently drop the clean prefix with probability $0.3$ by zeroing its normalized latents. Let $v_{\mathrm{both}}$ be the velocity with both conditions, $v_{-T}$ the velocity with text removed, and $v_{-R}$ the velocity with the reference zeroed. The three predictions share the current noisy chunk and the generated speech history. The guided sampler uses the following velocity in Eq.~\eqref{eq:euler}.
\begin{align}
v_{\mathrm{guided}} = v_{\mathrm{both}}
 &+ (s_T-1)(v_{\mathrm{both}}-v_{-T}) \nonumber\\
 &+ s_R(v_{\mathrm{both}}-v_{-R}),
\end{align}
where $s_T$ and $s_R$ weight the two guidance terms. Holding the generated history fixed makes the reference term specific to the original recording throughout the utterance. The text term separately steers the same chunk toward the transcript.

\subsection{Few-step distillation}
\noindent\textbf{Trajectory warm start.} The student starts from the 800k EMA teacher and uses one fully conditioned velocity prediction per Euler step. We freeze the teacher, text encoder, and audio codec. We interpolate guided 25-step teacher trajectories onto the four-step grid with $\Delta t=1/4$. For a start state $z_k$ and teacher endpoint $z_{k+1}^{T}$, we regress the predicted velocity to $(z_{k+1}^{T}-z_k)/\Delta t$ with mean squared error over target frames. When $z_k$ comes from a student rollout, the teacher integrates anew from $z_k$ over that interval. We also replace some earlier chunks with completed student rollouts, exposing the student to generated history at $t=1$ as in streaming inference.

\noindent\textbf{Distribution matching refinement.} We refine the student using conditional distribution matching distillation~\citep{dmd,dmd2}. For a target chunk synthesized by a four-step student rollout, let $\tilde{x}$ denote the final latent. We draw $t\sim\mathcal{U}(0.05,0.95)$ and form $z_t=(1-t)\epsilon+t\tilde{x}$, with Gaussian noise $\epsilon$. The reference and earlier chunks remain clean. An auxiliary velocity model learns to predict $\tilde{x}-\epsilon$ on the re-noised student samples. The frozen guided teacher and the auxiliary model receive the same $z_t$, flow time, text, duration, reference, and acoustic history.

For each predictor $j\in\{T,A\}$, let $\hat{x}_j=z_t+(1-t)v_j$. We form the output gradient direction $g=(\hat{x}_A-\hat{x}_T)/d$, where $d$ is the per-utterance mean of $|\tilde{x}-\hat{x}_T|$ over valid target frames and latent channels, floored at $10^{-4}$. The student minimizes
\begin{equation}
\mathcal{L}_{\mathrm{DMD}}=\tfrac12\operatorname{mean}_{\mathrm{target}}
 \bigl(\tilde{x}-\operatorname{sg}(\tilde{x}-g)\bigr)^2,
\end{equation}
where $\operatorname{sg}$ stops gradients through the entire target, including $d$. We take five auxiliary updates per student update. All four Euler steps run in the forward pass, and only the last two are differentiated.

\section{Experiments}

\subsection{Experimental setup}
\noindent\textbf{Training.} We precompute acoustic latents with the frozen RedAE encoder~\citep{firered}. We train the four-block ConvNeXt V2 text encoder~\citep{convnextv2} jointly with the flow generator on the English and Mandarin portions of Emilia~\citep{emilia}. We use AdamW on a single NVIDIA A100 80\,GB PCIe GPU with a peak learning rate of $10^{-4}$, 2{,}000 warmup steps, and cosine decay. Batches are grouped by utterance length and capped at 40{,}000 padded latent frames. We evaluate the exponential moving average of the weights at 800{,}000 updates.

\begin{table*}[!t]
  \centering
  \caption{Zero-shot synthesis on Seed-TTS Eval. Params gives the approximate size of the main generator or language model, excluding the audio codec. WER and CER are percentages. Bold marks the best score in each metric column, including ties.}
  \label{tab:seed-quality}
  \footnotesize
  \renewcommand{\arraystretch}{1.20}
  \begin{tabular*}{\textwidth}{@{\extracolsep{\fill}}lrrrrrrr@{}}
    \toprule
    & & \multicolumn{2}{c}{Seed-EN} & \multicolumn{2}{c}{Seed-ZH} & \multicolumn{2}{c}{Seed-Hard} \\
    \cmidrule(lr){3-4}\cmidrule(lr){5-6}\cmidrule(l){7-8}
    System & Params (M) & WER (\%) $\downarrow$ & SIM $\uparrow$ & CER (\%) $\downarrow$ & SIM $\uparrow$ & CER (\%) $\downarrow$ & SIM $\uparrow$ \\
    \midrule
    M5-TTS                    & 50  & 3.11 & 0.530 & 1.39 & 0.644 & 14.93 & 0.580 \\
    MOSS-TTS-Nano             & 100 & 5.58 & 0.457 & 4.52 & 0.613 & 17.07 & 0.592 \\
    Hojo-TTS-Light            & 80  & 2.67 & 0.162 & 1.88 & 0.379 & 15.68 & 0.343 \\
    Audio8-TTS Preview        & 170 & \textbf{1.82} & 0.566 & \textbf{1.35} & 0.680 & 13.54 & 0.631 \\
    \midrule
    RillTTS (25-step offline)   & 60  & 2.15 & \textbf{0.610} & 2.42 & \textbf{0.703} & \textbf{12.04} & \textbf{0.649} \\
    RillTTS (8-step streaming)  & 60  & 2.86 & 0.607 & 2.74 & 0.702 & 12.90 & 0.643 \\
    RillTTS (4-step DMD)        & 60  & 3.64 & 0.591 & 3.48 & 0.690 & 15.82 & 0.636 \\
    \bottomrule
  \end{tabular*}
\end{table*}

\noindent\textbf{Quality benchmarks.} We use the standard English and Mandarin subsets of Seed-TTS Eval~\citep{seedtts}, with 1{,}088 and 2{,}020 prompts, respectively. Seed-Hard adds 400 challenging Mandarin prompts. We evaluate M5-TTS~\citep{m5}, MOSS-TTS-Nano, Hojo-TTS-Light, and Audio8-TTS Preview on the same test items.\footnote{Official model releases: \url{https://github.com/OpenMOSS/MOSS-TTS-Nano}, \url{https://github.com/HojoAI/Hojo-TTS-Light}, and \url{https://huggingface.co/Edge0/Audio8-TTS-Preview-0.1b}.} All systems receive the same reference audio and target text. MOSS-TTS-Nano conditions on reference audio alone, while the other models also receive its transcript. We report mean utterance-level word error rate (WER) in English using Whisper large-v3~\citep{whisper} and character error rate (CER) in Mandarin using Paraformer-zh~\citep{paraformer}. Speaker similarity (SIM) is the mean cosine similarity between reference and synthesized speech embeddings from WavLM-Large with an ECAPA-TDNN head~\citep{wavlm,ecapa}. We concatenate the output chunks before scoring.

\noindent\textbf{Generation modes.} Both modes generate latents with chunk-causal attention. Streaming uses eight latent frames (320\,ms) in the first chunk and up to 32 (1.28\,s) in subsequent chunks. RedAE decodes only the new frames after each chunk, and the system returns the audio immediately. Offline uses up to 32 frames from the first chunk and decodes the utterance in one pass after all chunks have been generated. The teacher uses eight steps per chunk in streaming mode and 25 offline (Table~\ref{tab:seed-quality}). We set the text and reference guidance scales to $s_T=5$ and $s_R=2$. In the quality evaluation, we estimate target duration from the reference speaking rate and the target text length, using words for English and characters for Mandarin. We cap the combined duration of reference and continuation at 30\,s. Quality and CPU timing use the same streaming sampler and decoder.

\noindent\textbf{CPU timing.} All systems run at batch size one on the same four physical cores of an Intel Xeon Gold 6326 socket (2.90\,GHz), with five warm-up requests and the same 77 English and 32 Mandarin test requests. RillTTS runs in PyTorch FP32, and the baselines use their official CPU inference configurations. The primary timing starts after reference registration, which includes reference audio loading, resampling, and reusable voice feature extraction. The supplementary timing includes registration. Both include target-dependent processing and synthesis. We report pooled real-time factor (RTF), defined as total measured time to the last PCM chunk divided by total delivered audio duration, and median and 95th-percentile time to first audio (TTFA) for streaming systems. Timing comparisons use paired 95\% percentile bootstrap intervals from 10{,}000 request resamples stratified by language.

\noindent\textbf{Distillation evaluation.} We compare the 800k EMA teacher at eight and four Euler steps with the same classifier-free guidance (CFG). We evaluate the student after 1{,}000 trajectory warm-start updates and after 2{,}000 further distribution matching updates from that checkpoint. Both student checkpoints use four Euler steps and one conditional branch per step. We score all four configurations on Seed-EN and Seed-ZH. For quality differences between the student checkpoints, we report percentile 95\% confidence intervals from 10{,}000 paired bootstrap resamples of utterances within each language. All configurations use the same timing protocol, chunk schedule, and decoder. We estimate generator FLOPs for linear projections, convolutions, and attention matrix multiplications, including cache refreshes. We count two FLOPs per multiply-add and divide the total by the delivered audio duration. The estimate excludes the text encoder, audio codec, and elementwise operations.

\begin{table}[!t]
  \centering
  \caption{CPU timing without reference registration. Parentheses include registration. DMD denotes the four-step student evaluated on the same requests. TTFA and median first-chunk duration are in milliseconds. Bold marks the best primary result.}
  \label{tab:stream-speed}
  \setlength{\tabcolsep}{2pt}
  \footnotesize
  \renewcommand{\arraystretch}{1.04}
  \begin{tabular*}{\columnwidth}{@{\extracolsep{\fill}}lrrrr@{}}
    \toprule
    & & \multicolumn{2}{c}{TTFA $\downarrow$} & \\
    \cmidrule(lr){3-4}
    System & RTF $\downarrow$ & p50 & p95 & 1st chunk \\
    \midrule
    M5-TTS             & 1.066 & 548 & 587 & 220 \\
                       & (1.140) & (895) & (1{,}038) & \\
    \addlinespace[2pt]
    MOSS-TTS-Nano      & 1.516 & 234 & 277 & 80 \\
                       & (1.563) & (497) & (717) & \\
    \addlinespace[2pt]
    Hojo-TTS-Light     & 0.715 & --- & --- & --- \\
                       & (0.957) & & & \\
    \addlinespace[2pt]
    Audio8-TTS Preview & 6.339 & 4{,}700 & 5{,}797 & 511 \\
                       & (6.766) & (6{,}613) & (8{,}592) & \\
    \midrule
    RillTTS (8-step)   & 0.669 & 467 & 525 & 320 \\
                       & (0.742) & (833) & (1{,}065) & \\
    \addlinespace[2pt]
    RillTTS (DMD)                & \textbf{0.274} & \textbf{199} & \textbf{216} & 320 \\
                       & (0.344) & (548) & (714) & \\
    \bottomrule
  \end{tabular*}
\end{table}

\begin{figure*}[t]
  \centering
  \includegraphics[width=\textwidth]{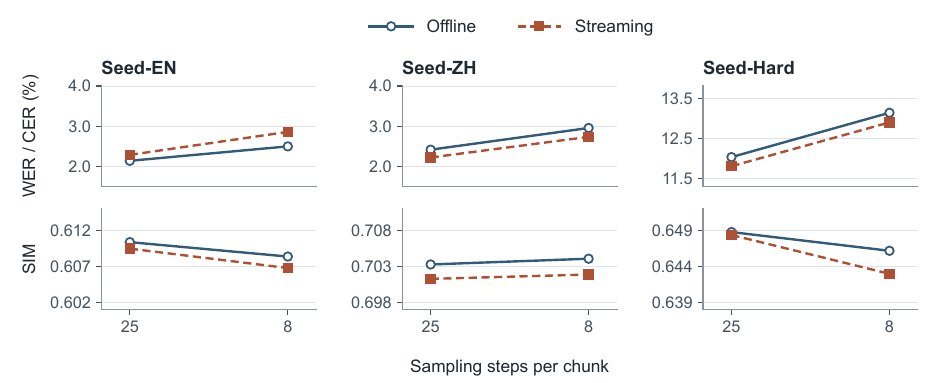}
  \caption{Effect of sampling steps and generation mode on synthesis quality. Within each row, the vertical axes have equal spans and dataset-specific limits.}
  \label{fig:steps-streaming}
\end{figure*}

\begin{table*}[t]
  \centering
  \caption{Effect of step reduction and distillation on RillTTS. Timings exclude reference registration. Bold marks the best value in each column.}
  \label{tab:distillation}
  \setlength{\tabcolsep}{2pt}
  \small
  \renewcommand{\arraystretch}{1.20}
  \begin{tabular*}{\textwidth}{@{\extracolsep{\fill}}lrrrrrrrr@{}}
    \toprule
    & \multicolumn{2}{c}{Seed-EN} & \multicolumn{2}{c}{Seed-ZH} & \multicolumn{4}{c}{CPU inference} \\
    \cmidrule(lr){2-3}\cmidrule(lr){4-5}\cmidrule(l){6-9}
    Configuration & WER (\%) $\downarrow$ & SIM $\uparrow$ & CER (\%) $\downarrow$ & SIM $\uparrow$
      & RTF $\downarrow$ & \shortstack[r]{TTFA p50 $\downarrow$\\(ms)} & \shortstack[r]{TTFA p95 $\downarrow$\\(ms)}
      & \shortstack[r]{Generator compute $\downarrow$\\(GFLOPs/s of audio)} \\
    \midrule
    Guided teacher (8 steps) & \textbf{2.86} & \textbf{0.607} & \textbf{2.74} & \textbf{0.702} & 0.669 & 467 & 525 & 141.43 \\
    Guided teacher (4 steps) & 16.62 & 0.543 & 12.52 & 0.645 & 0.469 & 326 & 379 & 103.81 \\
    Warm-start (4 steps) & 5.65 & 0.547 & 4.73 & 0.662 & \textbf{0.272} & \textbf{197} & \textbf{215} & \textbf{34.60} \\
    DMD student (4 steps) & 3.64 & 0.591 & 3.48 & 0.690 & 0.274 & 199 & 216 & \textbf{34.60} \\
    \bottomrule
  \end{tabular*}
\end{table*}

\subsection{Zero-shot synthesis quality}
\label{sec:synthesis-quality}
\noindent\textbf{Seed-EN and Seed-ZH.} Both streaming RillTTS variants have higher speaker similarity than all four baselines on the standard subsets (Table~\ref{tab:seed-quality}). The four-step DMD student retains SIM scores of 0.591 and 0.690 and achieves the lowest matched CPU RTF (0.274, Table~\ref{tab:stream-speed}). Its transcription error exceeds that of the eight-step model in both languages. Audio8-TTS Preview leads in transcription accuracy on both subsets.

\noindent\textbf{Seed-Hard.} RillTTS has the lowest observed CER (12.90\%). It is 0.64 percentage points below Audio8-TTS Preview (13.54\%), the closest baseline. The paired 95\% CI for the reduction spans zero ($[-1.15,2.38]$ points).

On the 200 tongue twisters, RillTTS reaches 14.65\% CER against 17.21\% for M5-TTS, a gap of 2.56 points. On the other 200 prompts the gap is 1.52 points (11.14\% vs. 12.66\%). The aggregate advantage is larger on the tongue twisters, where both models make more transcription errors.

\noindent\textbf{Sampling steps and transcription accuracy.} Reducing the same checkpoint from 25 to 8 steps raises transcription error across all three subsets in both modes (Fig.~\ref{fig:steps-streaming}). The largest increases are on Seed-Hard (1.10 points offline and 1.09 in streaming). The near-identical increases on this subset indicate that sensitivity to step count persists with either chunk and decoding schedule. On average, substitutions account for 0.75 points, deletions for 0.40, and insertions for $-0.06$. Substitutions account for roughly two-thirds of the increase, so the ASR alignments mainly show more incorrectly recognized characters, alongside some omissions. At eight steps, all three intervals for the transcription error difference between modes include zero.

\noindent\textbf{Generation mode and speaker similarity.} On Seed-ZH, streaming lowers whole-utterance SIM by 0.0019 at 25 steps and 0.0022 at eight steps (paired 95\% CI $[0.0005,0.0039]$ for the eight-step decrease). Reducing the step count changes SIM by less than 0.001 in either mode. In this comparison, using fewer steps has a clearer effect on transcription error, while the switch to streaming has a clearer effect on Mandarin SIM. Both modes use the same chunk-causal attention rule and differ in first-chunk size and decoding schedule.

\subsection{Acoustic conditioning analysis}
\label{sec:acoustic-conditioning}

\begin{table}[t]
  \centering
  \caption{Reference guidance ablation for eight-step RillTTS.}
  \label{tab:reference-guidance}
  \footnotesize
  \renewcommand{\arraystretch}{1.16}
  \begin{tabular*}{\columnwidth}{@{\extracolsep{\fill}}crrrr@{}}
    \toprule
    & \multicolumn{2}{c}{Seed-EN} & \multicolumn{2}{c}{Seed-ZH} \\
    \cmidrule(lr){2-3}\cmidrule(lr){4-5}
    $s_R$ & WER (\%) $\downarrow$ & SIM $\uparrow$ & CER (\%) $\downarrow$ & SIM $\uparrow$ \\
    \midrule
    0 & \textbf{2.34} & 0.477 & \textbf{2.22} & 0.606 \\
    1 & 2.73 & 0.565 & 2.54 & 0.669 \\
    2 & 2.86 & \textbf{0.607} & 2.74 & \textbf{0.702} \\
    \bottomrule
  \end{tabular*}
\end{table}

\noindent\textbf{Effect of reference guidance.} Speaker similarity is RillTTS's most consistent advantage across the standard subsets (Table~\ref{tab:seed-quality}). To examine the role of reference conditioning, we vary $s_R$ while keeping the generated history fixed across guidance branches. The fully conditioned branch receives the reference even at $s_R=0$. At $s_R=1$, English and Mandarin SIM gain 0.087 and 0.063, about two-thirds of the gains at $s_R=2$ (Table~\ref{tab:reference-guidance}). Raising $s_R$ from 1 to 2 further improves SIM and increases WER by 0.14 points and CER by 0.20 points (paired 95\% CI $[0.02,0.38]$ for CER). The reference guidance scale therefore lets us adjust the balance between speaker similarity and transcription accuracy at the same sampling budget.

\noindent\textbf{Speaker similarity in long utterances.} We split each of 164 Seed-Hard utterances lasting at least 15 seconds into equal thirds and score each third against the same reference. At eight streaming steps, raising $s_R$ from 0 to 2 increases final-third SIM by 0.089 (paired 95\% CI $[0.077,0.101]$), showing that reference guidance remains effective late in the utterance.

With $s_R=2$ and eight steps, SIM falls from 0.6315 to 0.4971 offline and from 0.6257 to 0.4971 in streaming. The difference in final-minus-initial SIM (streaming minus offline) is 0.0057 (paired 95\% CI $[-0.0082,0.0196]$). Together, the results show that the original reference still helps late in an utterance, and that speaker similarity declines under both decoding schedules with the shared chunk-causal continuation model.

\noindent\textbf{Sensitivity to perturbed acoustic history.} On 81 Seed-Hard utterances of at least 20 seconds, we perturb the preceding 32 history frames at the first chunk boundary at or after the midpoint, leaving emitted audio intact. At Gaussian noise RMS of 0.25 and 0.50 times the chunk's latent standard deviation, suffix CER rises by 1.23 and 1.28 points, and SIM falls by 0.0012 and 0.0034. At both levels, transcripts differ more from the control in the final 3.84-second window than in the first 3.84 seconds after perturbation. This pattern is consistent with the perturbation changing later speech through the generated history. The small changes in suffix CER and SIM indicate that RillTTS tolerates the tested perturbations even as the continuation changes.

\subsection{CPU streaming performance}

\noindent\textbf{CPU throughput.} Excluding registration, eight-step RillTTS achieves a pooled RTF of 0.669, 37.2\% below M5-TTS and 6.4\% below Hojo-TTS-Light, the closest baseline (paired 95\% CI $[4.9,7.8]\%$). RTF is below one for English (0.673) and Mandarin (0.663). Including registration, eight-step RillTTS has a pooled RTF of 0.742, below all four baselines (Table~\ref{tab:stream-speed}).

\noindent\textbf{First audio.} MOSS-TTS-Nano has the shortest median TTFA among baselines (234\,ms) and delivers 80\,ms of speech in its median first chunk. Eight-step RillTTS returns its first chunk at a median of 467\,ms, with four times as much playable audio (320\,ms). Over the full request set, eight-step RillTTS generates faster than playback (RTF 0.669), while MOSS-TTS-Nano takes longer than the audio it delivers (RTF 1.516). First-chunk duration and sustained throughput therefore give complementary context for TTFA.

\begin{figure*}[t]
  \centering
  \includegraphics[width=\textwidth]{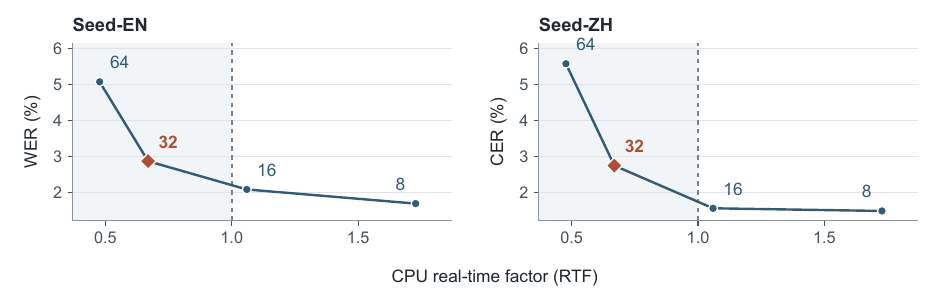}
  \caption{CPU speed excluding reference registration and transcription accuracy by continuation chunk length (latent frames). The dashed line marks real time, and the diamond marks the default.}
  \label{fig:chunk-length-tradeoff}
\end{figure*}

\noindent\textbf{Continuation chunk length.} We vary subsequent chunk length on the 800k checkpoint, fixing the first chunk at eight frames and sampling at eight steps per chunk (Fig.~\ref{fig:chunk-length-tradeoff}). We time the same 109 requests and score the full Seed-EN and Seed-ZH subsets. From 16 to 32 frames, RTF falls from 1.060 to 0.669, a 36.9\% reduction. Median TTFA stays within 454--470\,ms across settings. At 64 frames, RTF reaches 0.477, while WER and CER rise by 2.21 and 2.84 points relative to 32 frames (paired 95\% CIs $[1.66,2.81]$ and $[2.54,3.14]$). English SIM stays within 0.6045--0.6074. Mandarin SIM rises by 0.0085 from 8 to 32 frames and changes little at 64 frames.

The fixed short first chunk keeps startup latency stable as longer continuation chunks reduce how often the sampler refreshes context. Extending a continuation chunk from 8 to 64 frames increases the span generated in eight steps from 0.32 to 2.56 seconds. The sampler must align a longer span to the text before it can condition on the newly completed speech, which may contribute to the increase in transcription errors. At 32 frames, RillTTS has the lowest WER and CER among the settings with RTF below one.

Changing the step count also changes the cost of the first chunk. The eight-step, 64-frame teacher and the four-step, 32-frame teacher have similar RTFs (0.477 and 0.469). The former has lower WER and CER (5.08\% and 5.58\% versus 16.62\% and 12.52\%), while the latter produces first audio sooner (326 versus 454\,ms, Table~\ref{tab:distillation}).

\subsection{Effect of few-step distillation}

\noindent\textbf{Reducing the teacher's step budget.} With guidance held fixed, four Euler steps lower RTF from 0.669 to 0.469 and median TTFA from 467 to 326\,ms, while English WER and Mandarin CER rise by 13.76 and 9.78 points (Table~\ref{tab:distillation}).

\noindent\textbf{Effect of distribution matching.} Relative to the trajectory warm-start checkpoint, 2{,}000 distribution matching updates reduce English WER by 2.01 points (paired 95\% CI $[1.46,2.60]$) and Mandarin CER by 1.26 points ($[0.96,1.56]$). SIM improves by 0.0442 in English and 0.0283 in Mandarin. Both checkpoints use four Euler steps and one conditional branch per step. They have identical generator FLOP counts and similar RTFs (0.272 for warm-start and 0.274 after DMD), so the quality gains come at the same inference compute budget.

\noindent\textbf{Quality and speed after distillation.} Trajectory warm-start recovers about 80\% of the transcription gap from direct step reduction in both languages. English SIM rises only from 0.543 to 0.547 at warm-start, then reaches 0.591 after distribution matching. The full pipeline recovers 94\% and 92\% of the English WER and Mandarin CER gaps, and 76\% and 79\% of the corresponding SIM gaps. Relative to the four-step guided teacher, the distilled student lowers WER by 12.98 points and CER by 9.04 points. It also reduces generator compute by 66.7\% and RTF by 41.6\%.

Relative to the eight-step teacher, the student reduces RTF by 59.1\% (paired 95\% CI $[58.9,59.3]\%$) and median TTFA by 268\,ms ($[263,273]$\,ms), with WER and CER within 0.78 and 0.74 points, respectively. The eight-step model retains the highest SIM, while the student offers a lower-latency operating point.

Trajectory warm-start recovers most of the transcription accuracy lost through step reduction, while distribution matching further improves speaker similarity. The two stages thus exhibit complementary recovery patterns.

\noindent\textbf{Generator compute.} The guided teacher uses three condition branches per Euler step, giving 24 branch-wise predictions per chunk at eight steps and 12 at four. The student uses four predictions. Relative to the eight-step teacher, generator FLOPs fall by 75.5\% and CPU RTF by 59.1\%. At each chunk boundary, the sampler rebuilds the attention key-value cache and convolutional context from the reference and completed chunks, then reuses them across Euler steps. Refreshes account for about 64\% of the student's estimated generator FLOPs, leaving at most 36\% that further step reduction could save with the same chunk schedule and cache implementation.

\section{Conclusion}
RillTTS delivers zero-shot speech faster than playback on a CPU. A short first chunk keeps startup latency stable as continuation chunks grow, and 32-frame continuation gives the lowest transcription error among the tested chunk lengths with RTF below one. Reference-specific guidance improves speaker similarity even late in an utterance, while similarity declines over time in both streaming and offline modes. Trajectory warm-start recovers about 80\% of the transcription gap from direct step reduction, and most of the English SIM recovery occurs after distribution matching. The four-step student further reduces RTF and first-audio latency. Cache refreshes account for about 64\% of its estimated generator FLOPs, limiting the compute savings available from further step reduction.

\section*{Limitations}
The four-step student still has higher transcription error and lower speaker similarity than the eight-step teacher. This quality cost matters when selecting a configuration for latency-sensitive use. On long Seed-Hard utterances, similarity to the reference declines from the first to the final third in both offline and streaming synthesis, even with reference guidance. Our history perturbation experiment probes one trained checkpoint under controlled Gaussian perturbations. Establishing how much the training procedure contributes to this tolerance would require a matched model trained with clean history.

\bibliography{references}

@inproceedings{emilia,
  author = {Haorui He and Zengqiang Shang and Chaoren Wang and Xuyuan Li and Yicheng Gu and Hua Hua and Liwei Liu and Chen Yang and Jiaqi Li and Peiyang Shi and Yuancheng Wang and Kai Chen and Pengyuan Zhang and Zhizheng Wu},
  title = {{Emilia}: An Extensive, Multilingual, and Diverse Speech Dataset for Large-Scale Speech Generation},
  booktitle = {2024 IEEE Spoken Language Technology Workshop (SLT)},
  pages = {885--890},
  doi = {10.1109/SLT61566.2024.10832365},
  year = {2024}
}

@article{seedtts,
  author = {Philip Anastassiou and Jiawei Chen and Jitong Chen and others},
  title = {{Seed-TTS}: A Family of High-Quality Versatile Speech Generation Models},
  journal = {arXiv preprint arXiv:2406.02430},
  url = {https://arxiv.org/abs/2406.02430},
  year = {2024}
}

@article{firered,
  author = {Feiyu Shen and Fenglong Xie and Junjie Li and Kun Xie and Lei Xie and Xu Tang and Xuelong Geng and Yan Jia and Yao Hu and Yichen Han and Yichen Wu and Ziqi Dai and Junjie Chen and Kai Huang and Manzhen Wei and Yixuan Li},
  title = {{FireRedAudio}: A General-Purpose Audio Language Model with Decoupled Continuous Representations for Understanding and Generation},
  journal = {arXiv preprint arXiv:2608.24168},
  url = {https://arxiv.org/abs/2608.24168},
  year = {2026}
}

@inproceedings{convnextv2,
  author = {Sanghyun Woo and Shoubhik Debnath and Ronghang Hu and Xinlei Chen and Zhuang Liu and In So Kweon and Saining Xie},
  title = {{ConvNeXt V2}: Co-Designing and Scaling {ConvNets} with Masked Autoencoders},
  booktitle = {Proceedings of the IEEE/CVF Conference on Computer Vision and Pattern Recognition},
  year = {2023},
  pages = {16133--16142}
}

@inproceedings{mmdit,
  author = {Patrick Esser and Sumith Kulal and Andreas Blattmann and Rahim Entezari and Jonas M{\"u}ller and Harry Saini and Yam Levi and Dominik Lorenz and Axel Sauer and Frederic Boesel and Dustin Podell and Tim Dockhorn and Zion English and Robin Rombach},
  title = {Scaling Rectified Flow Transformers for High-Resolution Image Synthesis},
  booktitle = {Proceedings of the 41st International Conference on Machine Learning},
  year = {2024},
  pages = {12606--12633},
  volume = {235},
  series = {Proceedings of Machine Learning Research},
  publisher = {PMLR},
  url = {https://proceedings.mlr.press/v235/esser24a.html}
}

@inproceedings{flowmatching,
  author = {Yaron Lipman and Ricky T. Q. Chen and Heli Ben-Hamu and Maximilian Nickel and Matt Le},
  title = {Flow Matching for Generative Modeling},
  booktitle = {International Conference on Learning Representations},
  year = {2023}
}

@article{valle,
  author = {Sanyuan Chen and Chengyi Wang and Yu Wu and Ziqiang Zhang and Long Zhou and Shujie Liu and Zhuo Chen and Yanqing Liu and Huaming Wang and Jinyu Li and Lei He and Sheng Zhao and Furu Wei},
  title = {Neural Codec Language Models Are Zero-Shot Text to Speech Synthesizers},
  journal = {IEEE Transactions on Audio, Speech and Language Processing},
  volume = {33}, pages = {705--718}, year = {2025}, doi = {10.1109/TASLPRO.2025.3530270}
}

@inproceedings{voicebox,
  author = {Matthew Le and Apoorv Vyas and Bowen Shi and Brian Karrer and Leda Sari and Rashel Moritz and Mary Williamson and Vimal Manohar and Yossi Adi and Jay Mahadeokar and Wei-Ning Hsu},
  title = {{Voicebox}: Text-Guided Multilingual Universal Speech Generation at Scale},
  booktitle = {Advances in Neural Information Processing Systems},
  year = {2023}, volume = {36}
}

@inproceedings{livespeech,
  author = {Trung Dang and David Aponte and Dung Tran and Kazuhito Koishida},
  title = {{LiveSpeech}: Low-Latency Zero-shot Text-to-Speech via Autoregressive Modeling of Audio Discrete Codes},
  booktitle = {Proceedings of Interspeech}, pages = {3395--3399}, year = {2024},
  doi = {10.21437/Interspeech.2024-1192}
}

@article{m5,
  author = {Wenhao Li and Jingbin Hu and Shengming Ling and Xiaming Ren and Haoyu Zhang and Jinrui Liang and Hanke Xie and Qirui Zhan and Guobin Ma and Huakang Chen and Chunbo Hao and Jianguo Zheng and Wenkang Hou and Dake Guo and Yuepeng Jiang and Linhan Ma and Yunxiang Chen and Houdun Liu and Su Feng and Chuang Ding and Pengcheng Zhu and Liumeng Xue and Lei Xie},
  title = {{M5-TTS}: A Mini-Scale Multilingual and Multi-Dialect Text-to-Speech Language Model with Multi-Token Prediction},
  journal = {arXiv preprint arXiv:2611.10162},
  url = {https://arxiv.org/abs/2611.10162},
  year = {2026}
}

@inproceedings{pocket,
  author = {Simon Rouard and Manu Orsini and Axel Roebel and Neil Zeghidour and Alexandre D{\'e}fossez},
  title = {Continuous Audio Language Models},
  booktitle = {International Conference on Learning Representations},
  year = {2026}
}

@inproceedings{zipvoice,
  author = {Han Zhu and Wei Kang and Zengwei Yao and Liyong Guo and Fangjun Kuang and Zhaoqing Li and Weiji Zhuang and Long Lin and Daniel Povey},
  title = {{ZipVoice}: Fast and High-Quality Zero-Shot Text-to-Speech with Flow Matching},
  booktitle = {2025 IEEE Automatic Speech Recognition and Understanding Workshop (ASRU)},
  pages = {1--8},
  doi = {10.1109/ASRU65441.2025.11433841},
  year = {2025}
}

@article{cosyvoice2,
  author = {Zhihao Du and Yuxuan Wang and Qian Chen and Xian Shi and Xiang Lv and Tianyu Zhao and Zhifu Gao and Yexin Yang and Changfeng Gao and Hui Wang and Fan Yu and Huadai Liu and Zhengyan Sheng and Yue Gu and Chong Deng and Wen Wang and Shiliang Zhang and Zhijie Yan and Jingren Zhou},
  title = {{CosyVoice 2}: Scalable Streaming Speech Synthesis with Large Language Models},
  journal = {arXiv preprint arXiv:2412.10117},
  url = {https://arxiv.org/abs/2412.10117},
  year = {2024}
}

@inproceedings{dmd,
  author = {Tianwei Yin and Micha{\"e}l Gharbi and Richard Zhang and Eli Shechtman and Fr{\'e}do Durand and William T. Freeman and Taesung Park},
  title = {One-step Diffusion with Distribution Matching Distillation},
  booktitle = {Proceedings of the IEEE/CVF Conference on Computer Vision and Pattern Recognition},
  pages = {6613--6623},
  year = {2024}
}

@inproceedings{dmd2,
  author = {Tianwei Yin and Micha{\"e}l Gharbi and Taesung Park and Richard Zhang and Eli Shechtman and Fr{\'e}do Durand and William T. Freeman},
  title = {Improved Distribution Matching Distillation for Fast Image Synthesis},
  booktitle = {Advances in Neural Information Processing Systems},
  year = {2024}
}

@article{cadis,
  author = {Baotong Tian and Ke Chen and Yunyun Wang and Haonan Chen and Zeyu Jin},
  title = {{CaDiS}: Causal Diffusion Transformer for Streaming Speech Generation},
  journal = {arXiv preprint arXiv:2611.38447},
  url = {https://arxiv.org/abs/2611.38447},
  year = {2026}
}

@inproceedings{prodiff,
  author    = {Rongjie Huang and Zhou Zhao and Huadai Liu and Jinglin Liu and Chenye Cui and Yi Ren},
  title     = {{ProDiff}: Progressive Fast Diffusion Model for High-Quality Text-to-Speech},
  booktitle = {Proceedings of the 30th ACM International Conference on Multimedia},
  year      = {2022},
  pages     = {2595--2605},
  doi       = {10.1145/3503161.3547855}
}

@inproceedings{comospeech,
  author    = {Zhen Ye and Wei Xue and Xu Tan and Jie Chen and Qifeng Liu and Yike Guo},
  title     = {{CoMoSpeech}: One-Step Speech and Singing Voice Synthesis via Consistency Model},
  booktitle = {Proceedings of the 31st ACM International Conference on Multimedia},
  year      = {2023},
  pages     = {1831--1839},
  doi       = {10.1145/3581783.3612061}
}

@inproceedings{whisper,
  author = {Alec Radford and Jong Wook Kim and Tao Xu and Greg Brockman and Christine McLeavey and Ilya Sutskever},
  title = {Robust Speech Recognition via Large-Scale Weak Supervision},
  booktitle = {Proceedings of the 40th International Conference on Machine Learning},
  year = {2023},
  pages = {28492--28518},
  volume = {202},
  series = {Proceedings of Machine Learning Research},
  url = {https://proceedings.mlr.press/v202/radford23a.html}
}

@inproceedings{paraformer,
  author = {Zhifu Gao and Shiliang Zhang and Ian McLoughlin and Zhijie Yan},
  title = {{Paraformer}: Fast and Accurate Parallel Transformer for Non-autoregressive End-to-End Speech Recognition},
  booktitle = {Proceedings of Interspeech},
  year = {2022},
  pages = {2063--2067},
  doi = {10.21437/Interspeech.2022-9996}
}

@article{wavlm,
  author = {Sanyuan Chen and Chengyi Wang and Zhengyang Chen and Yu Wu and Shujie Liu and Zhuo Chen and Jinyu Li and Naoyuki Kanda and Takuya Yoshioka and Xiong Xiao and Jian Wu and Long Zhou and Shuo Ren and Yanmin Qian and Yao Qian and Jian Wu and Michael Zeng and Xiangzhan Yu and Furu Wei},
  title = {{WavLM}: Large-Scale Self-Supervised Pre-Training for Full Stack Speech Processing},
  journal = {IEEE Journal of Selected Topics in Signal Processing},
  year = {2022},
  volume = {16},
  number = {6},
  pages = {1505--1518},
  doi = {10.1109/JSTSP.2022.3188113}
}

@inproceedings{ecapa,
  author = {Brecht Desplanques and Jenthe Thienpondt and Kris Demuynck},
  title = {{ECAPA-TDNN}: Emphasized Channel Attention, Propagation and Aggregation in {TDNN} Based Speaker Verification},
  booktitle = {Proceedings of Interspeech},
  year = {2020},
  pages = {3830--3834},
  doi = {10.21437/Interspeech.2020-2650}
}

\end{document}